\documentclass[aps,prb,twocolumn,superscriptaddress,floatfix,longbibliography]{revtex4-2}

\usepackage{amsmath,amssymb,amsfonts}
\usepackage{bm}
\usepackage{graphicx}
\usepackage[colorlinks=true,linkcolor=blue,citecolor=blue,urlcolor=blue]{hyperref}

\DeclareMathOperator{\Tr}{Tr}
\DeclareMathOperator{\Wind}{Wind}
\DeclareMathOperator{\diag}{diag}
\newcommand{\RePart}{\mathrm{Re}}
\newcommand{\ImPart}{\mathrm{Im}}

\begin{document}

\title{Generalized bulk-entanglement correspondence in non-Hermitian chiral moir\'e lattices}


\author{Guo-Qing Zhang}
\email{zhangptnoone@huznu.edu.cn}
\affiliation{Research Center for Quantum Physics, Huzhou Normal University, Huzhou 313000, P. R. China}
\author{Shi-Hai Dong}
\email{dongsh2@yahoo.com}
\affiliation{Research Center for Quantum Physics, Huzhou Normal University, Huzhou 313000, P. R. China}
\affiliation{Laboratorio de Ciencias de la Informaci\'{o}n Cu\'{a}ntica, Centro de Investigaci\'{o}n en Computaci\'{o}n, Instituto Polit\'{e}cnico Nacional, UPALM, 07700, Ciudad de M\'exico, M\'exico}
\author{Dan-Wei Zhang}
\email{danweizhang@m.scnu.edu.cn}
\affiliation{Key Laboratory of Atomic and Subatomic Structure and Quantum Control (Ministry of Education), Guangdong Basic Research Center of Excellence for Structure and Fundamental Interactions of Matter, South China Normal University, Guangzhou 510006, China}
\affiliation{Guangdong Provincial Key Laboratory of Quantum Engineering and Quantum Materials, School of Physics, South China Normal University, Guangzhou 510006, China}

\date{\today}

\begin{abstract}
Recent studies of non-Hermitian systems have opened opportunities for exploring exotic topological phases with complex energy gaps and biorthogonal entanglement entropy. However, how entanglement tracks decoupled chiral block topology in line-gap and point-gap phases remains largely unexplored. Here, we study the bulk-entanglement and its correspondence with the two spectral topologies in a one-dimensional non-Hermitian chiral moir\'e lattice. In this system, we first show that breaking Hermiticity decouples the chiral off-diagonal blocks with winding number pair $(W_+, W_-)$, whose sum distinguishes line-gap from point-gap phases. We then numerically demonstrate a generalized bulk-entanglement correspondence, where the number of biorthogonal entanglement occupancy spectrum pairs at $\RePart(\xi)=0.5$ obeys $N_{\mathrm{pairs}} = \min(-W_+, W_-)$ for both gapped phases. These entanglement zero modes exhibit robust sublattice polarization on opposite entanglement boundaries, and the entanglement entropy transitions from area-law saturation in line-gap phases to logarithmic scaling in point-gap phases. Furthermore, we analytically verify this generalized bulk-entanglement correspondence, supported with exact numerical results for various system parameters. Our results establish a unified framework linking complex Berry phases, spectral topology, and entanglement entropy in non-Hermitian chiral lattices. 
\end{abstract}

\maketitle

\section{Introduction}

Topological phases of matter, characterized by quantized bulk topological invariants and symmetry-protected boundary states, have emerged as a central field in condensed matter physics and artificial systems~\cite{su1979,hasan2010,qi2011,Zhang2018,Tan2019,Qian2025}. Within the Hermitian symmetry classification~\cite{chiu2016}, one-dimensional (1D) systems with chiral (sublattice) symmetry are governed by a single integer winding number, which simultaneously determines the quantized Berry phase under periodic boundary conditions (PBC) and zero-energy edge modes under open boundary conditions (OBC) via the conventional bulk-boundary correspondence~\cite{PhysRevB.96.184516}. Moreover, topological order has been solidly connected to ground-state quantum entanglement via the degeneracy of midgap entanglement zero modes at the eigenvalue $\xi = 0.5$ in the single-particle entanglement occupancy spectrum (EOS)~\cite{li2008,fidkowski2010,peschel2003} and the scaling behavior of the entanglement entropy~\cite{chang2020,guo2021,tu2022,ZhangGQ2026,qcdc-1bdv}. On the other hand, moir\'e superlattices formed by the superposition of misaligned periodic potentials have emerged as a platform for engineering topological band structures in both two-dimensional (2D)~\cite{dean2013hofstadter,PhysRevLett.122.016401,zhang2020twist,Crepel2024,Cui2024} and 1D systems~\cite{gonccalves2024incommensurability,ren2024realizing,PhysRevB.109.045105,zhang2025reentrant}. In Hermitian 2D moir\'e systems, enlarged superlattice periodicities flatten the energy bands, stabilizing unconventional superconductivity, correlated Chern insulators~\cite{cao2018unconventional,nuckolls2020strongly,PhysRevLett.131.016001,PhysRevLett.132.036501}, and the fractional quantum anomalous Hall effect~\cite{PhysRevLett.106.236804,PhysRevX.13.031037,PhysRevB.110.115146,Zhao2025}. Analogous 1D moir\'e superlattices have been investigated in incommensurate or collapsed carbon nanotubes~\cite{PhysRevLett.124.106101}, bichromatic optical lattices~\cite{PhysRevLett.126.036803}, and synthetic frequency dimensions~\cite{PhysRevLett.130.143801}, where commensurate and incommensurate modulations give rise to reentrant topological transitions~\cite{zhang2025reentrant} and quasi-fractal density waves~\cite{gonccalves2024incommensurability}.

Recent studies of open and dissipative systems have introduced rich non-Hermitian phenomena into topology without Hermitian counterparts~\cite{ashida2020,ding2022,okuma2023}, including complex-energy line and point gaps~\cite{gong2018}, exceptional degeneracies~\cite{ding2022}, and the non-Hermitian skin effect (NHSE)~\cite{yao2018,okuma2020,zhang2020correspondence,DWZhang2020b}. In particular, non-reciprocal hoppings induce anomalous localization and break the conventional bulk-boundary correspondence under OBC~\cite{lee2016,martinezalvarez2018,DW2020TAI,Tang2021,Tang2020b}, which is restored by non-Bloch band theory and the generalized Brillouin zone (GBZ)~\cite{kunst2018,yokomizo2019,borgnia2020,yang2020}. Experimentally, non-Hermitian spectral windings, generalized bulk-boundary correspondence, and the NHSE have been demonstrated in quantum photonic lattices~\cite{xiao2020,weidemann2020}, synthetic-dimension ring resonators~\cite{wang2021}, topolectrical circuits~\cite{helbig2020}, and ultracold atoms~\cite{liang2022}. Incorporating non-Hermitian effects into moir\'e superlattices uncovers distinct signatures of exotic phases, such as topological rainbow trapping in lossy twisted photonic crystals~\cite{zhao2022} and valley-resolved NHSE in 1D moir\'e graphene bilayers~\cite{shao2024}. Simultaneously, biorthogonal generalizations of entanglement have revealed negative central charges, exceptional bound states, and skin-effect-induced entanglement transitions in non-Hermitian systems~\cite{chang2020,guo2021,modak2021,lee2022exceptional,tu2022,kawabata2023,fossati2023,chou2025}. However, the relationship between decoupled chiral invariants and entanglement zero-mode degeneracy in non-Hermitian systems remains largely unexplored. In particular, it is unclear whether a quantitative bulk-entanglement correspondence persists inside purely point-gap phases where line-gap separability breaks down and the spectral vorticity is nonzero~\cite{herviou2019,ortega2022,zhou2026}.

In this work, we address this question by investigating a 1D non-Hermitian extended Su-Schrieffer-Heeger (SSH) chain with commensurate moir\'e intracell modulations and non-reciprocal hoppings. Within the reduced moir\'e Brillouin zone (mBZ) and supercell Bloch representation, we show that chiral blocks produce an independent pair of complex Berry phases with winding numbers $(W_+, W_-)$ satisfying $W_+ \le 0$ and $W_- \ge 0$. The sum $W_E = W_+ + W_-$ governs the spectral vorticity around $E = 0$ and separates real line-gap phases with $-W_+ = W_-$ from point-gap phases with $-W_+ \neq W_-$. By combining exact analytical phase boundaries with biorthogonal correlation-matrix calculations, we uncover that the number of EOS pairs at $\RePart(\xi) = 0.5$ is fixed by $N_{\mathrm{pairs}} = \min(-W_+, W_-)$ in both line-gap and point-gap phases. The corresponding EOS eigenstates are sublattice polarized on opposite entanglement cuts. We further present the analytical mechanism of this generalized bulk-entanglement correspondence, connecting the point-gap Fermi cuts directly to the destruction of midgap EOS states. We also verify this correspondence in a second moir\'e model with shorter hopping range.

The rest of this paper is organized as follows.  In Sec.~\ref{sec2}, we introduce the non-Hermitian extended  moir\'e SSH Hamiltonian and topological invariants. Section \ref{sec3} is devoted to numerically revealing the bulk-entanglement correspondence. We then analytically generalize our main findings in Sec.~\ref{sec4}. A brief discussion and conclusion are finally given in Sec.~\ref{secf}.

\section{Model and methods\label{sec2}}

\subsection{Non-Hermitian extended SSH model with moir\'e modulation}

We start by considering a 1D non-Hermitian extended SSH chain with a moir\'e supercell modulating the intracell hoppings $t_0(j)$. The total number of unit cells is $L = N_s\,a_1 a_2$ ($2L$ sites), with $N_s$ denoting the number of moir\'e supercells and $d_k = a_1 a_2$ the commensurate moir\'e period with coprime $a_1$ and $a_2$~\cite{ZhangGQ2026}. Each unit cell $j$ contains two sublattice sites $A$ and $B$. The tight-binding Hamiltonian reads
\begin{align}
  H &= \sum_{j=1}^{L} t_0(j)\left(c_{A,j}^\dagger c_{B,j} + c_{B,j}^\dagger c_{A,j}\right) \nonumber \\
  &\quad + \sum_{j}t_1\left(c_{B,j}^\dagger c_{A,j+1} + c_{A,j+1}^\dagger c_{B,j}\right) \nonumber \\
  &\quad + \sum_{j}\left(J_{\kappa L}\, c_{B,j}^\dagger c_{A,j+\kappa} + J_{\kappa R}\, c_{A,j+\kappa}^\dagger c_{B,j}\right),
  \label{eq:H_real}
\end{align}
where $c_{A,j}^\dagger$ ($c_{B,j}^\dagger$) is the fermion creation operator on sublattice $A$ ($B$) of unit cell $j$. The intercell hopping amplitude is $t_1 = 1 - \varepsilon$, and the intracell hopping amplitude is $t_0(j) = 1 + \varepsilon + m_o(j)$, with the moir\'e term $m_o(j) = m_o \cos(\frac{2\pi j}{a_1}) + m_o \cos(\frac{2\pi j}{a_2})$. Here $\varepsilon$ is the nearest-neighbor dimerization parameter, $m_o$ denotes the moir\'e modulation strength, $a_1, a_2 > 1$ are two commensurate periods, $\kappa$ specifies the long-range hopping distance, and $J_{\kappa L} \neq J_{\kappa R}$ induces the non-reciprocal effect. In the absence of the moir\'e potential ($m_o = 0$) and long-range hoppings ($J_{\kappa L} = J_{\kappa R} = 0$), Eq.~\eqref{eq:H_real} reduces to the standard Hermitian SSH chain~\cite{su1979}.

Under PBC, Eq.~\eqref{eq:H_real} can be Fourier transformed into the folded-momentum basis $q_m(k) = k + 2\pi m / d_k$ ($m = 0, 1, \dots, d_k - 1$), where $k \in [0, 2\pi/d_k)$ spans the reduced mBZ. Because all terms in Eq.~\eqref{eq:H_real} couple exclusively between sublattices $A$ and $B$, the $2d_k \times 2d_k$ Bloch Hamiltonian obeys exact chiral (sublattice) symmetry,
\begin{equation}
  \Gamma H(k) \Gamma^{-1} = -H(k), \qquad \Gamma = \sigma_z \otimes I_{d_k},
\end{equation}
and takes the block off-diagonal form
\begin{equation}
  H(k) = \begin{pmatrix} 0 & h_+(k) \\ h_-(k) & 0 \end{pmatrix}.
\end{equation}
Here the $d_k \times d_k$ chiral blocks $h_+(k)$ and $h_-(k)$ read
\begin{align}
  h_+(k) &= \diag_m[(1+\varepsilon) + (1-\varepsilon)e^{-i q_m(k)} \nonumber \\
  &\quad + J_{\kappa R} e^{-i\kappa q_m(k)}] + h_{\mathrm{mo}}, \label{eq:hp} \\
  h_-(k) &= \diag_m[(1+\varepsilon) + (1-\varepsilon)e^{+i q_m(k)} \nonumber \\
  &\quad + J_{\kappa L} e^{+i\kappa q_m(k)}] + h_{\mathrm{mo}}, \label{eq:hm}
\end{align}
where $\diag_m$ constructs a diagonal matrix with $m = 0, 1, \dots, d_k - 1$, and $h_{\mathrm{mo}}$ is a $k$-independent matrix coupling $m \leftrightarrow (m \pm a_2) \bmod d_k$ and $m \leftrightarrow (m \pm a_1) \bmod d_k$ with hopping weight $m_o/2$. The model also holds particle-hole symmetry with energies obey $E(-k) = -E^*(k)$. In the complex plane, the energy spectrum is symmetric with respect to the real and imaginary axes. We fix $a_1 = 2$ and $a_2 = 3$ in the following study, which makes the analytical phase boundaries more tractable, and focus on the third-neighbor non-reciprocal model ($\kappa = 3$) with $\varepsilon = 0.5$ and $J_{3R} = 4 - J_{3L}$, which shows a rich phase diagram. In Sec.~\ref{sec4}, we further analytically derive our main conclusion and numerically examine the second-neighbor situation ($\kappa = 2$) with $\varepsilon = 0.1$ and $J_{2R} = 2 - J_{2L}$ to demonstrate universality.

\subsection{Complex Berry phase}

In Hermitian chiral models ($h_- = h_+^\dagger$), a single winding number characterizes the bulk topology \cite{SLZhu2011,Mei2020,Zhang2024}. When $J_{\kappa L} \neq J_{\kappa R}$, $h_+(k)$ and $h_-(k)$ decouple into two independent non-Hermitian blocks with their individual winding numbers, which are naturally formulated via the complex Berry phase~\cite{garrison1988,dattoli1990,liang2013,lieu2018,shen2018}. Defining $\det h_\pm(k) = r_\pm(k) e^{i\theta_\pm(k)}$ in polar form with $r_\pm(k) = |\det h_\pm(k)| > 0$, the block complex Berry connection can be written as
\begin{align}
  \mathbf{A}_\pm(k) &= i \Tr[h_\pm(k)^{-1}\partial_k h_\pm(k)] \nonumber \\
  &= -\partial_k \theta_\pm(k) + i\,\partial_k \ln r_\pm(k).
\end{align}
The first term measures the phase velocity of $\det h_\pm(k)$ around the complex origin, while the last term captures local non-Hermitian norm amplification across momentum space. Because $r_\pm(k)$ is positive and periodic across the reduced mBZ, the imaginary part integrates to zero over a closed cycle, yielding two quantized complex Berry (Zak) phases $\gamma_\pm = -2\pi W_\pm$ with integer winding numbers
\begin{equation}
  W_\pm = \frac{1}{2\pi i}\int_0^{2\pi/d_k} \partial_k \ln \det h_\pm(k)\, dk.
\end{equation}

It is worth emphasizing that the hopping structure of Eqs.~\eqref{eq:hp}--\eqref{eq:hm} enforces a universal sign constraint on the winding pairs $(W_+, W_-)$. Setting $\zeta = e^{-ik}$ and $\omega = e^{2\pi i / d_k}$, every element of $h_+(\zeta)$ is a polynomial in $\zeta$ with non-negative powers. By the shift invariance $h_+(\zeta\omega^{-1}) = X h_+(\zeta) X^{-1}$, only powers of $w=\zeta^{d_k}=e^{-i d_k k}$ survive in the determinant, reducing $\det h_+(k)$ to an exact polynomial $Q_+(w)$ of degree $\kappa$ (a cubic polynomial for $\kappa = 3$ and a quadratic one for $\kappa=2$; see Appendices~\ref{app:k3_boundaries} and \ref{app:k2_boundaries} for examples). Because $Q_+(w)$ is analytic with no poles inside $|w| < 1$, the argument principle yields a winding number equal to the number of zeros $N_{\mathrm{zeros}}$ inside $|w|<1$ for clockwise contour integration of $Q_+$. We then get
\begin{equation}
  W_+ = -N_{\mathrm{zeros}}(Q_+ \text{ in } |w| < 1),
\end{equation}
with $W_+ \le 0$ universally. Conversely, $\det h_-(k) = Q_-(u)$ is polynomial in non-negative powers of $u = e^{i d_k k}$ with counterclockwise $|u| = 1$, giving
\begin{equation}
  W_- = +N_{\mathrm{zeros}}(Q_- \text{ in } |u| < 1),
\end{equation}
with $W_- \ge 0$ universally.

\subsection{Gap classification}

Because eigenvalues of $H(k)$ come in $\pm e_n(k)$ pairs, $\det H(k) = (-1)^{d_k} \det h_+(k)\det h_-(k) = (-1)^{d_k}\prod_{n=1}^{d_k}e_n(k)^2$, the total spectral winding number of $H(k)$ around the reference energy $E = 0$ is directly given by the sum of the two block winding numbers~\cite{gong2018},
\begin{equation}
  W_E = \frac{1}{2\pi i}\int_0^{2\pi/d_k} \partial_k \ln \det H(k)\, dk = W_+ + W_-.
\end{equation}
If the system holds a chiral-symmetric real line gap ($\RePart\,e_n(k) \neq 0$ for all $k$), each positive (negative) real-part branch of $e_n(k)$ remains confined to the right (left) half complex plane, so $\prod_n e_n(k)^2$ cannot wind around the reference energy $E = 0$. Hence a real line gap requires $W_E = 0$, i.e., $-W_+ = W_-$. Whenever $-W_+ \neq W_-$, one necessarily has $W_E \neq 0$, which topologically forbids a real line gap through $\RePart(E) = 0$ and guarantees a point-gap phase exhibiting the NHSE under OBC~\cite{okuma2020}.

\begin{figure}[tbp]
  \centering
  \includegraphics[width=\columnwidth]{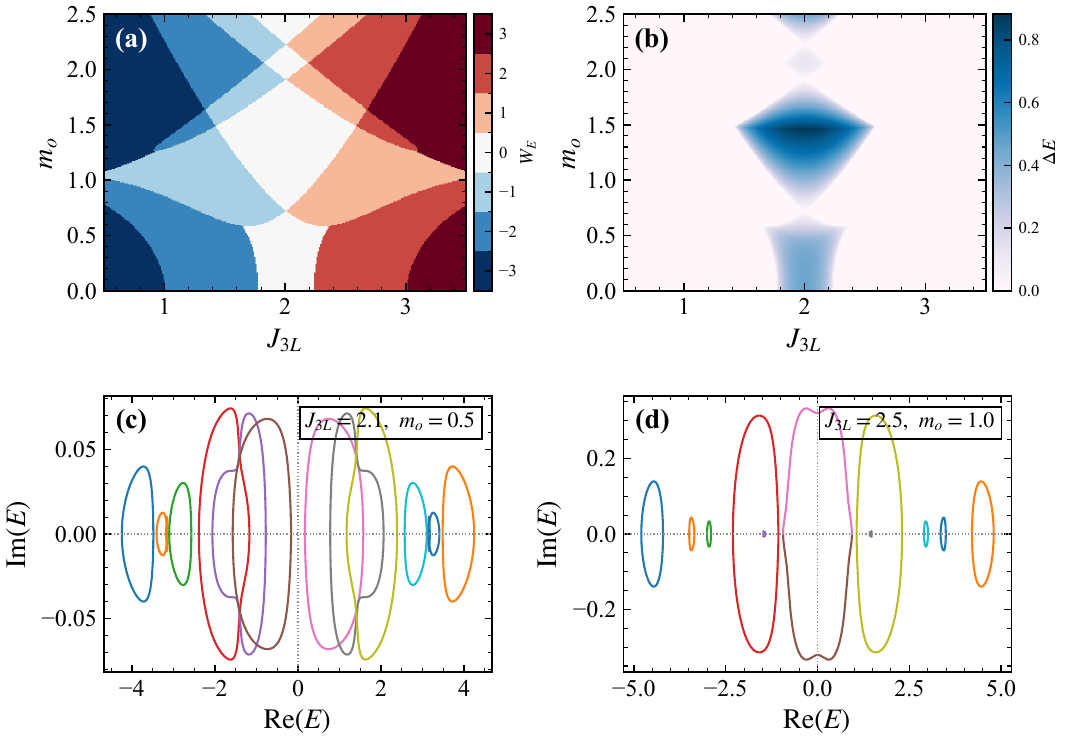}
  \caption{Spectral gap topology of the $\kappa = 3$ model. (a) 2D phase diagram of the spectral winding number $W_E = W_+ + W_-$ in the $(J_{3L}, m_o)$ plane. (b) Half-filling real energy gap $\Delta E$ computed with $N_k = 1024$ momentum samples in the mBZ. $E(k)$ in the $(\RePart\,E, \ImPart\,E)$ plane for (c) a real line gap at $(J_{3L}, m_o) = (2.1, 0.5)$ and (d) a point gap at $(J_{3L}, m_o) = (2.5, 1.0)$. Other parameters are $a_1 = 2$, $a_2 = 3$, $\varepsilon = 0.5$, and $J_{3R} = 4 - J_{3L}$.}
  \label{fig:1}
\end{figure}

In Fig.~\ref{fig:1} (a), we display the spectral winding number $W_E$ in the $(J_{3L}, m_o)$ parameter plane for the $\kappa = 3$ model, which reveals a rich mosaic pattern of $W_E = 0$ phases (white regions) surrounded by $W_E \in \{\pm 1, \pm 2, \pm 3\}$ point-gap phases. For consistency, we also compute the half-filling real energy gap $\Delta E = \min_k [\RePart\,E_{d_k+1}(k) - \RePart\,E_{d_k}(k)]$ for $N_k = 1024$ momentum samples $k_j=2\pi j/(d_kN_k)$ ($j=0,1,\cdots,N_k-1$), which is large enough to achieve convergent energy gaps, in Fig.~\ref{fig:1} (b). The regions with a finite real line gap (blue regions with $\Delta E > 0$) lie exactly within $W_E = 0$, while every $W_E \neq 0$ phase corresponds to $\Delta E = 0$. To illustrate the line and point gap spectral structures directly, we also plot the complex energy bands $E(k)$ at two representative points in Figs.~\ref{fig:1} (c) and \ref{fig:1} (d). Figure~\ref{fig:1} (c) for $(J_{3L}, m_o) = (2.1, 0.5)$ shows the bands are cleanly separated across the vertical axis $\RePart(E) = 0$, forming a real-line-gap phase. In contrast, at $(J_{3L}, m_o) = (2.5, 1.0)$ depicted in Fig.~\ref{fig:1} (d), the complex spectrum forms closed loops encircling $E = 0$, indicating a nontrivial point-gap energy winding.

\section{Bulk-entanglement correspondence\label{sec3}}

\subsection{Biorthogonal correlation matrix}

Since the energy winding alone may not be sufficient to capture all bulk topological properties, we turn to the entanglement spectrum and reveal a bulk-entanglement correspondence that holds for both real line-gap and point-gap phases. The biorthogonal many-body ground states $|\Psi_R\rangle$ and $\langle\Psi_L|$ at half filling define the single-particle biorthogonal correlation matrix~\cite{herviou2019,chang2020}
\begin{equation}
  C_{ij}^{LR} = \langle \Psi_L | c_j^\dagger c_i | \Psi_R \rangle.
\end{equation}
Partitioning the SSH chain into two spatial bipartitions $\mathcal{A}$ and $\mathcal{B}$ (we use calligraphic letters $\mathcal{A}, \mathcal{B}$ for the entanglement bipartition to distinguish them from the sublattice labels $A, B$) and restricting $C^{LR}$ to a contiguous bipartition $\mathcal{A}$ of $L_{\mathcal{A}}$ unit cells yields the truncated correlation matrix $C_{\mathcal{A}}$, whose eigenvalues $\{\xi_n\}$ constitute the single-particle EOS and determine the complex biorthogonal von Neumann entanglement entropy
\begin{equation}
  S = -\sum_{n}\Big[\xi_n \ln \xi_n + (1 - \xi_n)\ln(1 - \xi_n)\Big].
\end{equation}
When evaluating the complex von Neumann entropy, eigenvalues with $|\ImPart(\xi_n)| < 10^{-12}$ are aligned to the upper side of the logarithmic branch cut [$\RePart(\xi_n) + i0^+$] to maintain branch consistency across parameter sweeps.

For numerical and analytical flexibility in practice, we derive the real-space correlation matrix from the momentum-space Hamiltonian $H(k)$. See Appendix~\ref{app:corr_matrix} for the explicit derivation of $C^{LR}$ from the folded-momentum Hamiltonian $H(k)$. Let $H(k)|R_{n,\pm}(k)\rangle = \pm e_n(k)|R_{n,\pm}(k)\rangle$ and $H(k)^\dagger|L_{n,\pm}(k)\rangle = \pm e_n^*(k)|L_{n,\pm}(k)\rangle$ denote the biorthonormal right and left Bloch eigenstates satisfying $\langle L_{m,\alpha}(k)|R_{n,\beta}(k)\rangle = \delta_{mn}\delta_{\alpha\beta}$. Using $H(k)^2 = \diag[h_+(k)h_-(k), h_-(k)h_+(k)]$, the biorthonormal right and left eigenvectors of block $h_+(k)h_-(k)$ are $\{|\psi_n^A(k)\rangle, \langle\tilde\psi_n^A(k)|\}$. We can further define the other block's right eigenvector $|\psi_n^B(k)\rangle=e_n(k)^{-1}h_-(k)|\psi_n^A(k)\rangle$ and left eigenvector $\langle\tilde\psi_n^B(k)|=e_n(k)^{-1}\langle\tilde\psi_n^A(k)|h_+(k)$. The Bloch eigenstate has a biorthonormal sublattice eigenvector structure
\begin{align}
|R_{n,\pm}(k)\rangle &= \frac{1}{\sqrt{2}} \begin{pmatrix} |\psi_n^A(k)\rangle \\ \pm |\psi_n^B(k)\rangle \end{pmatrix}, \\
|L_{n,\pm}(k)\rangle &= \frac{1}{\sqrt{2}} \begin{pmatrix} |\tilde\psi_n^A(k)\rangle \\ \pm |\tilde\psi_n^B(k)\rangle \end{pmatrix}.
\end{align}
Fixing the $\RePart\, e_n(k)>0$ branch, the $d_k$ occupied bands at half filling are $|R_{n,-}(k)\rangle$ with energies $-e_n(k)$ satisfying $\RePart[-e_n(k)] < 0$. The occupied-band projector takes the exact chiral form
\begin{align}
  \mathbf{P}_{\mathrm{occ}}(k) &= \sum_{n=1}^{d_k} |R_{n,-}(k)\rangle\langle L_{n,-}(k)| \nonumber \\
  &= \frac{1}{2}\begin{pmatrix} I_{d_k} & -P_+(k) \\ -P_-(k) & I_{d_k} \end{pmatrix},
  \label{eq:P_occ}
\end{align}
where the flattened non-unitary chiral blocks are given by
\begin{align}
  P_-(k) = P_+(k)^{-1} = h_-(k)[h_+(k)h_-(k)]^{-1/2}, 
\end{align}
with $[h_+h_-]^{-1/2} = \sum_{n=1}^{d_k} e_n(k)^{-1}|\psi_n^A(k)\rangle\langle\tilde\psi_n^A(k)|$. Transforming Eq.~\eqref{eq:P_occ} to real space and ordering bipartition $\mathcal{A}$ reveals that $C_{\mathcal{A}}$ is a chiral block-Toeplitz matrix
\begin{equation}
  C_{\mathcal{A}} = \frac{1}{2}I_{2L_{\mathcal{A}}} - \frac{1}{2}\begin{pmatrix} 0 & T_{L_{\mathcal{A}}}(P_+) \\ T_{L_{\mathcal{A}}}(P_-) & 0 \end{pmatrix},
  \label{eq:C_A_toeplitz}
\end{equation}
where $[T_{L_\mathcal{A}}(\Phi)]_{j, j'} =(2\pi)^{-1} \int dk\sum_{m,n} e^{i [q_m(k) j-q_n(k)j']}[\Phi]_{m, n}$ for indices $j, j'$ in the bipartition $\mathcal{A}$. Because $\Gamma_{\mathcal{A}}(C_{\mathcal{A}} - \frac{1}{2}I)\Gamma_{\mathcal{A}}^{-1} = -(C_{\mathcal{A}} - \frac{1}{2}I)$ with bipartition chiral operator $\Gamma_{\mathcal{A}}$, all EOS eigenvalues come in chiral pairs $\xi_\pm = \frac{1}{2} \pm \frac{\mu}{2}$, where $\mu$ is generally a complex number. In particular, exact zero modes sit at $\xi = 0.5$ for $\mu = 0$, and $\RePart(\xi_\pm) = 0.5$ is preserved for pure imaginary $\mu$.

\subsection{Phase diagrams of winding pairs and EOS}

In this subsection, we numerically investigate the bulk-entanglement correspondence, relating non-Hermitian winding pairs $(W_+, W_-)$ to EOS zero modes $\RePart(\xi_\pm)=0.5$. To clearly reveal the complete bulk-entanglement phase diagram, we numerically evaluate winding pairs $(W_+, W_-)$ along with the number of EOS zero modes $N_{\RePart(\xi)=0.5}$ in the $(J_{3L}, m_o)$ parameter space. In addition, we derive analytical phase boundary curves by locating roots of the cubic determinant polynomial $Q_+(w) = 0$ on the unit circle $|w| = 1$ (see Appendix~\ref{app:k3_boundaries}), with the $W_-$ boundaries obtained directly from the reflection symmetry $J_{3L} \to 4 - J_{3L}$.

\begin{figure}[tbp]
  \centering
  \includegraphics[width=\columnwidth]{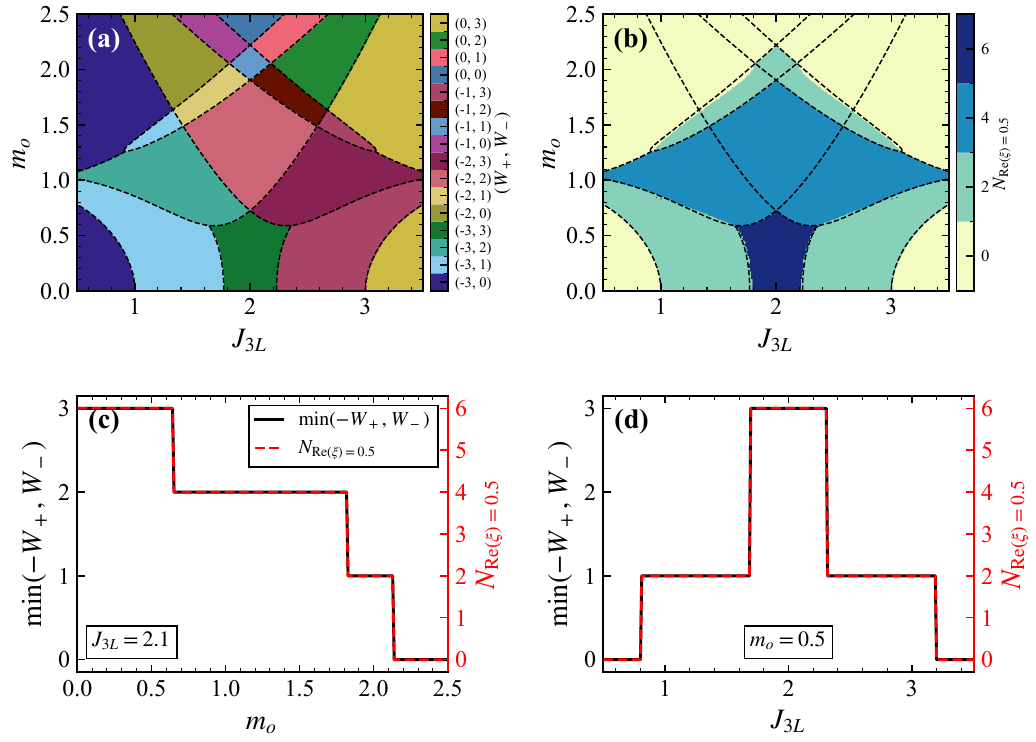}
  \caption{Bulk-entanglement correspondence for the $\kappa = 3$ model. 2D phase diagrams of (a) the winding pair $(W_+, W_-)$ and (b) the number of single-particle EOS zero modes $N_{\RePart(\xi)=0.5}$ plotted in the $(J_{3L}, m_o)$ plane, with analytical phase boundaries depicted as black dashed curves. Line plots of $\min(-W_+, W_-)$ (solid black) and $N_{\mathrm{pairs}}$ (dashed red) as functions of (c) $m_o$ at fixed $J_{3L} = 2.1$ and (d) $J_{3L}$ at fixed $m_o = 0.5$. The EOS is calculated using $N_s=128$ with half-chain bipartition; other parameters are the same as in Fig.~\ref{fig:1}.}
  \label{fig:2}
\end{figure}

Figure~\ref{fig:2} (a) presents the $(W_+, W_-)$ phase diagram for $\kappa = 3$, including various phases from $W_\pm = 0$ up to $|W_\pm| = 3$ whose numerically determined boundaries are consistent with the analytical dashed curves. We then display $N_{\RePart(\xi)=0.5}$ with half-chain bipartition in Fig.~\ref{fig:2} (b), overlaid with the same exact phase boundaries. Because a finite size $N_s=128$ is used to calculate the correlation matrix and EOS, we count zero modes satisfying $|\RePart(\xi) - 0.5| < \delta$ with a small tolerance $\delta = 0.01$. The phase boundaries of zero-mode counts are in good agreement with the winding-pair phase transitions across the entire parameter space, leading to the following relation
\begin{equation}
  N_{\mathrm{pairs}} = \frac{1}{2} N_{\RePart(\xi)=0.5} = \min(-W_+, W_-),
  \label{eq:min_rule}
\end{equation}
where the factor of $2$ reflects the chiral pair structure of the EOS under PBC, and we take into account the sign constraint derived previously in the $\min$ operation. Equation~\eqref{eq:min_rule} holds not only in real line-gap phases such as $(-3, 3)$, $(-2, 2)$, and $(-1, 1)$, but also in all point-gap phases such as $(-2, 3)$, $(-3, 2)$, and $(0, 1)$. For a clearer comparison, we show 1D cuts at fixed $J_{3L} = 2.1$ [Fig.~\ref{fig:2} (c)] and fixed $m_o = 0.5$ [Fig.~\ref{fig:2} (d)] while varying $m_o$ and $J_{3L}$, respectively. In both figures, $N_{\mathrm{pairs}}$ tracks $\min(-W_+, W_-)$ across multiple topological transition points and plateaus with no distinguishable deviations in the vicinity of phase boundaries.

\subsection{Entanglement edge modes}

Another important property of EOS zero modes is the polarized localization of the corresponding eigenstates with respect to sublattice sites. From Eq.~\eqref{eq:C_A_toeplitz}, an eigenstate $(\psi_A, \psi_B)^T$ of $C_{\mathcal{A}}$ at $\xi = 0.5$ satisfies the decoupled equations $T_{L_{\mathcal{A}}}(P_+)\psi_B = 0$ and $T_{L_{\mathcal{A}}}(P_-)\psi_A = 0$. Consequently, the $\RePart(\xi) = 0.5$ modes are strictly sublattice polarized: modes residing on sublattice $B$ belong to the $T_{L_{\mathcal{A}}}(P_+)$ block and localize near one entanglement bipartition cut, while modes residing on sublattice $A$ belong to the $T_{L_{\mathcal{A}}}(P_-)$ block and localize near the opposite entanglement bipartition cut.

\begin{figure}[tbp]
  \centering
  \includegraphics[width=\columnwidth]{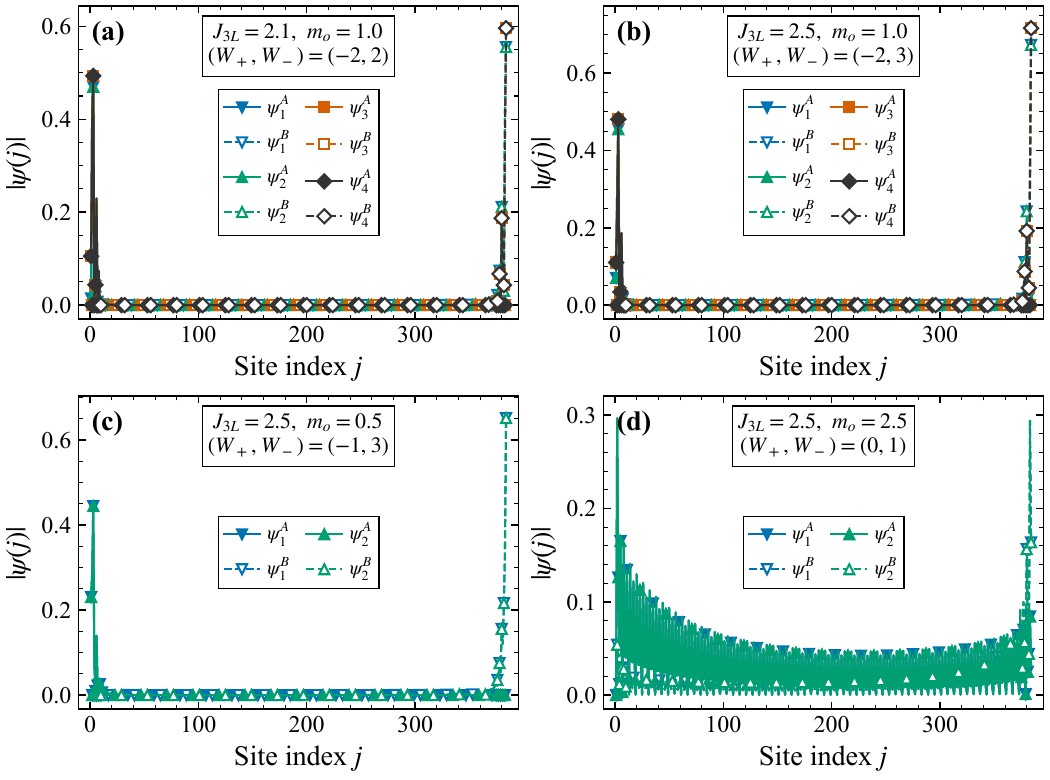}
  \caption{EOS eigenstate amplitudes $|\psi(j)|$ for the $\kappa=3$ model. (a) Four localized modes for the line-gap phase at $(J_{3L}, m_o) = (2.1, 1.0)$ with $\min(-W_+,W_-)=2$. (b) Four localized modes for the point-gap phase at $(J_{3L}, m_o) = (2.5, 1.0)$ with $\min(-W_+,W_-)=2$. (c) Two localized modes for the point-gap phase at $(J_{3L}, m_o) = (2.5, 0.5)$ with $\min(-W_+,W_-)=1$. (d) No localized mode for $(J_{3L}, m_o) = (2.5, 2.5)$ with $\min(-W_+,W_-) = 0$, where the states are bulk extended. Sublattice $A$ ($\psi_n^A$) and sublattice $B$ ($\psi_n^B$) are distinguished by solid lines with filled markers and dashed lines with open markers, respectively. Here $N_s=128$, and other parameters are the same as in Fig.~\ref{fig:1}.}
  \label{fig:3}
\end{figure}

This chiral entanglement bipartition edge signature is numerically verified in Fig.~\ref{fig:3} for four representative topological phases. In the line-gap phase $(W_+, W_-) = (-2, 2)$ at $(J_{3L}, m_o) = (2.1, 1.0)$ [Fig.~\ref{fig:3} (a)], four exponentially localized EOS modes (two pairs) with sublattice $A$ and sublattice $B$ amplitudes are sharply polarized to opposite bipartition edges. Crucially, four similar sublattice-polarized entanglement edge modes survive in the point-gap phase $(W_+, W_-) = (-2, 3)$ at $(J_{3L}, m_o) = (2.5, 1.0)$ [Fig.~\ref{fig:3} (b)] with $W_E = +1$. Reducing $W_+$ to $-1$ in the point-gap phase $(W_+, W_-) = (-1, 3)$ at $(J_{3L}, m_o) = (2.5, 0.5)$ [Fig.~\ref{fig:3} (c)] leaves exactly two localized modes. Finally, in the $(W_+, W_-) = (0, 1)$ phase at $(J_{3L}, m_o) = (2.5, 2.5)$ [Fig.~\ref{fig:3} (d)] with $\min(-W_+, W_-) = 0$, no localized entanglement edge modes exist and the two eigenvalues closest to $\RePart(\xi) = 0.5$ are delocalized bulk states.

\subsection{Entanglement entropy scaling}

The real line-gap and point-gap phases exhibit distinct scaling laws for the real part of the biorthogonal entanglement entropy $\RePart(S)$, which has previously been used to characterize the energy winding from the perspective of conformal field theory (CFT)~\cite{qcdc-1bdv}. In a real line-gap phase ($W_E = 0$), $P_\pm(k)$ is smooth for the half-filled many-body ground state and $S$ obeys a 1D area law, which saturates to a vanishing effective central charge $c = 0$ as the system size $L$ or bipartition length $l$ increases. In contrast, in a point-gap phase ($W_E \neq 0$), the Fermi-cut discontinuities at $\RePart(E) = 0$ for a half-filled state generate a gapless bulk EOS continuum and produce logarithmic CFT-like scaling under PBC~\cite{calabrese2004,chang2020},
\begin{align}
  \RePart(S) &= \frac{c}{3}\ln \left(\frac{L}{\pi}\sin\frac{\pi l}{L}\right) + s_0,
  \label{eq:EE_scaling}
\end{align}
where $c$ is the effective central charge and $s_0$ is a nonuniversal constant. For the system size $L$ scaling, we use a half-chain bipartition $l=L/2$, and for the bipartition-length scaling, we define the periodic chord length $d(l)$ for a bipartition length $l$ in an $L = N_s\,a_1 a_2$ chain as $d(l) = \frac{L}{\pi}\sin\left(\frac{\pi l}{L}\right)$.

\begin{figure}[tbp]
  \centering
  \includegraphics[width=\columnwidth]{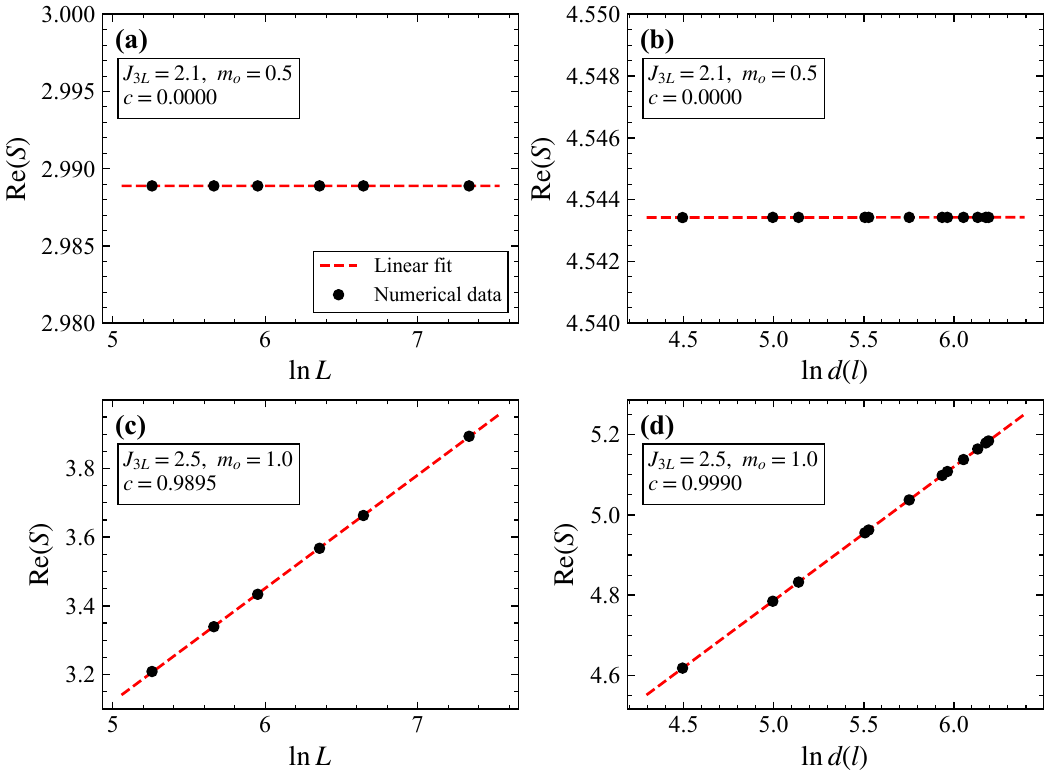}
  \caption{Finite-size scaling of the entanglement entropy $\RePart(S)$ in the $\kappa = 3$ model. (a,b) Real line-gap phase at $(J_{3L}, m_o) = (2.1, 0.5)$ plotted against (a) $\ln L$ for half-chain cuts and (b) $\ln d(l)$ at fixed $N_s = 256$. (c,d) Point-gap phase at $(J_{3L}, m_o) = (2.5, 1.0)$ depicted versus (c) $\ln L$ and (d) $\ln d(l)$ at fixed $N_s = 256$. Dashed red lines denote linear fits to Eq.~\eqref{eq:EE_scaling}. $N_s \in \{32, 48, 64, 96, 128, 256\}$ for (a,c). Other parameters are the same as in Fig.~\ref{fig:1}.}
  \label{fig:4}
\end{figure}

In Fig.~\ref{fig:4}, we compare both scaling protocols at the same two parameter points analyzed in Figs.~\ref{fig:1} (c) and \ref{fig:1} (d). In the real line-gap phase at $(J_{3L}, m_o) = (2.1, 0.5)$ [Figs.~\ref{fig:4} (a,b)], $\RePart(S)$ remains nearly constant for both $\ln L$ and $\ln d(l)$ scalings, yielding an effective central charge $c \approx 0$ consistent with the 1D area law (as the entanglement cut area is constant when varying $L$ or $d(l)$). On the other hand, in the point-gap phase at $(J_{3L}, m_o) = (2.5, 1.0)$ [Figs.~\ref{fig:4} (c,d)], $\RePart(S)$ grows linearly with both $\ln L$ and $\ln d(l)$ with a consistent finite effective central charge $c\approx 1$.

\section{Generalization of bulk-entanglement correspondence\label{sec4}}

\subsection{Analytical derivation}

We first connect operators in the mBZ momentum $k$ with the full Brillouin zone (BZ) momentum $K=d_kk$. Note that shifting $k \to k + 2\pi/d_k$ permutes $q_m(k) \to q_{m+1}(k)$, so $h_\pm(k + 2\pi/d_k) = X h_\pm(k) X^{-1}$ with the cyclic shift matrix $X_{m,(m+1)\bmod d_k} = 1$. Thus, $\det h_\pm(k + 2\pi/d_k) = \det h_\pm(k)$ is strictly periodic in the mBZ. To work in a $2\pi$-periodic full Bloch basis over $K \in [0, 2\pi)$, we apply the unitary transformation $V(k)$ with each element $V_{r,m}(k) = d_k^{-1/2} e^{i(k + 2\pi m/d_k)r}$ ($r = 0, \dots, d_k - 1$) to $h_\pm(k)$. Noting that $V(k+2\pi/d_k)=V(k)S^{-1}$, $V(k)V^\dagger(k)=I$, and defining
\begin{equation}
 \tilde{h}_\pm(K) = V(k) h_\pm(k) V^\dagger(k),
\end{equation} we arrive at $\tilde{h}_\pm(K + 2\pi) = \tilde{h}_\pm(K)$, with $\det \tilde{h}_\pm(K) = \det h_\pm(k)$ preserved identically. Thus, working in the mBZ $k$ or full BZ $K$ gives exactly the same result.

We now present the analytical mechanism underlying Eq.~\eqref{eq:min_rule} in the full BZ $K$ notation. First, we consider the multi-band biorthogonal Berry connection of the $d_k$ occupied states $|R_{n,-}(K)\rangle$. Writing $U_A(K) = (|\psi_1^A\rangle, \dots, |\psi_{d_k}^A\rangle)$ and using $|\psi_n^B\rangle = P_-(K)|\psi_n^A\rangle$, where $P_-(K)=V(k)P_-(k)V(k)^\dagger$, the trace of the occupied-band connection reads
\begin{align}
  \Tr\mathbf{A}(K) & = i \sum_{n=1}^{d_k} \langle L_{n,-}(K)|\partial_K |R_{n,-}(K) \rangle  \nonumber \\
  &=\frac{i}{2} \sum_{n=1}^{d_k} \left( \langle \tilde\psi^A_n|\partial_K \psi^A_n \rangle + \langle \tilde\psi^B_n|\partial_K \psi^B_n \rangle \right)  \\
   &= i \sum_{n=1}^{d_k} \langle\tilde\psi^A_n|\partial_K\psi^A_n\rangle + \frac{i}{2}\Tr\left[ P_-^{-1}(K)\partial_KP_-(K)\right]  \nonumber \\
  & = i\,\partial_K \ln \det U_A(K) + \frac{i}{2}\,\partial_K \ln \det P_-(K). \nonumber
\end{align}
The complex Berry phase arises from the second term, where $\det P_-(K)=\sqrt{\det\tilde{h}_-(K)/\det\tilde{h}_+(K)}$.

In the real line-gap regime ($W_E = W_+ + W_- = 0$), the occupied states have energies $-e_n(K)$ with $\RePart [-e_n(K)] < 0$ everywhere for our filling, and $P_\pm(K)$ are smooth on $[0, 2\pi)$. The quantized Berry phase is $\gamma=\int_0^{2\pi}\Tr\mathbf{A}(K)\,dK=-\pi \nu$, with $\nu=(W_--W_+)/2=\min(-W_+,W_-)$. From Eq.~(\ref{eq:C_A_toeplitz}), the zero mode satisfies $T_{L_{\mathcal{A}}}(P_-)\psi^A_l=0$. We define $p_-(K)=\det P_-(K)$, and factorize $p_-(K)=p_-^{(+)}(e^{iK})e^{i\nu K}p_-^{(-)}(e^{-iK})$ into positive-frequency ($e^{inK}, n\geq0$) and negative-frequency ($e^{-inK}, n\geq0$) factors, the real-space wave function at supercell index $M$ reads
\begin{equation}
\psi^A_l(M)=\int_0^{2\pi}\frac{dK}{2\pi} e^{iK(M-l)}[p_-^{(-)}(e^{-iK})]^{-1},
\end{equation} with $l=0,\dots,\nu-1$. The decay rate of $|\psi_l^A(M)|\sim e^{-Md_k/\xi_\mathrm{loc}}$ is governed by the nearest singularity of $[p_-^{(-)}(e^{-iK})]^{-1}$ outside the unit disk $|e^{-iK}|=1$, thus exponentially localized at the left cut. Under spatial reflection, the winding sign reverses and yields $-\Wind(\det P_+) = \nu$ localized zero modes on sublattice $B$ at the right cut. Together, the two cuts produce $\nu = \min(-W_+, W_-)$ pairs at $\xi = 0.5 \pm O(e^{-L_{\mathcal{A}}/\xi_{\mathrm{loc}}})$.

In the point-gap regime ($-W_+ \neq W_-$), we still have $\gamma=-\pi\nu$, and obtain the overall winding $\nu=(W_--W_+)/2$, which can be a half-integer in point-gap region. The squared eigenvalues $\lambda_n(K) = e_n(K)^2$ cross the negative real axis at $M_F = M_{\mathrm{CCW}} + M_{\mathrm{CW}}$ purely imaginary Fermi momenta $\{K_F^{(\alpha)}\}_{\alpha=1}^{M_F}$, where $M_{\mathrm{CCW}}$ and $M_{\mathrm{CW}}$ stand for counterclockwise and clockwise crossings, respectively. Wind $\lambda_n(K)$ around the origin $\kappa$ times requires cross the negative real axis $\kappa$ times, so the number of purely imaginary Fermi momenta is $M_F=|W_-+W_+|$ for this minimal crossing case. In the following, we also discuss the deviation of this identity in the narrow near-boundary region, where additional crossings emerge.

Because $p_-(K)$ is piecewise continuous at half filling with $M_F$ sign jumps, we apply the Fisher-Hartwig factorization~\cite{fisher1968,bottcher2006}:
\begin{equation}
  p_-(K) = g_-(K)\, e^{i \tilde\nu K}\prod_{\alpha=1}^{M_F} \varphi_{K_F^{(\alpha)},\,+}(K),
\end{equation}
where $g_-(K)$ has zero winding, $\tilde\nu=\nu-M_F/2 \in \mathbb{Z}$, and each pure-jump factor $\varphi_{K_0,+}(K) = \exp\{\frac{i}{2}[(K - K_0)\bmod 2\pi - \pi]\}$ carries $+1/2$ unit of smooth phase winding while producing a sign jump ratio $\varphi_{K_0,+}(K_0^+)/\varphi_{K_0,+}(K_0^-)=-1$ when $K=K_0$. We further factorize the jump factor into positive- and negative-frequency parts as
$\varphi_{K_F^{(\alpha)},+}(K)=(1-e^{i(K-K_F^{(\alpha)})})^{1/2}(1-e^{-i(K-K_F^{(\alpha)})})^{-1/2}$. The total negative-frequency part is then $p_-^{(-)}(w)=g_-^{(-)}(w)\prod_{\alpha=1}^{M_F}(1-e^{iK_F^{(\alpha)}}w)^{-1/2}$, with $w=e^{-iK}$. The zero-mode wave function is then
\begin{align}
  \psi^A_l(M) &= \oint_{|w|=1}\frac{dw}{2\pi iw} w^{-(M-l)} \left[g_-^{(-)}(w)\right]^{-1} \nonumber \\
  &\quad \times \prod_{\alpha=1}^{M_F}\left(1-e^{iK_F^{(\alpha)}}w\right)^{\frac{1}{2}},
\end{align}
which decays as $|\psi_l^A(M)|\sim M^{-3/2}$ for $l = 0, \dots, \tilde{\nu} - 1$ is localized at the left cut. If we pull one extra shift $e^{iK}$ from the jump factor so that $\tilde\nu \to \tilde\nu + 1$, the jump factor becomes $-e^{-iK_F^{(1)}}e^{iK}(1-e^{i(K-K_F^{(1)})})^{-1/2}(1-e^{-i(K-K_F^{(1)})})^{1/2}$, and the exponents of both the positive- and negative-frequency components flip. This flip causes the wave function to decay as $|\psi_l^A(M)|\sim M^{-1/2}$, forming a bulk-extended profile with a $1/\sqrt{M}$ tail. Thus, each of the $M_F$ jumps connects $+p_-(K_F^{(\alpha)-})$ to $-p_-(K_F^{(\alpha)-})$ across the origin, generating a gapless continuum of bulk EOS eigenvalues along $(0, 1)$ while absorbing $1/2$ unit of smooth phase winding from $\nu$. The surviving $\nu-M_F/2$ unremovable zero-mode pairs reduce identically to
\begin{align}
  N_{\mathrm{pairs}} &= \nu - \frac{M_F}{2} \nonumber \\
  &=\frac{W_- - W_+ - |W_+ + W_-|}{2} \nonumber \\
  &= \min(-W_+, W_-).
  \label{eq:min_proof}
\end{align}

\begin{figure}[tbp]
  \centering
  \includegraphics[width=\columnwidth]{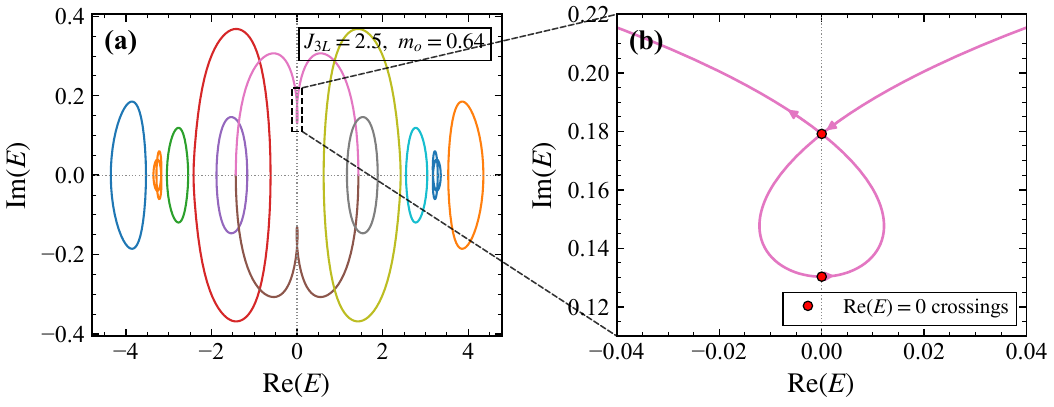}
  \caption{Energy spectrum lobes for the $\kappa = 3$ model. (a) Full complex energy spectrum $E(k)$ for $(J_{3L}, m_o) = (2.5, 0.64)$ in the $(\RePart\,E, \ImPart\,E)$ plane, with the dashed box highlighting the upper self-crossing lobe plotted in (b). Other parameters are the same as in Fig.~\ref{fig:1}.}
  \label{fig:5}
\end{figure}

We note that the narrow deviations from $N_{\mathrm{pairs}} = \min(-W_+, W_-)$ observed near phase boundaries for $|W_E|<3$ in Fig.~\ref{fig:2} (b) arise primarily from subleading imaginary-axis band crossings. Because $W_\pm$ are point-gap invariants defined around $E = 0$ whereas $\mathbf{P}_{\mathrm{occ}}$ employs the real line-gap occupation rule $\RePart(-e_n(k)) < 0$, multi-lobed moir\'e bands near topological transitions can bulge across the imaginary axis and return without encircling $E = 0$. This creates $2\Delta m$ additional imaginary-axis Fermi points ($M_F = |W_+ + W_-| + 2\Delta m$) while leaving $(W_+, W_-)$ unchanged, thereby analytically reducing Eq.~\eqref{eq:min_proof} to a modified zero-mode pair count $\tilde N_{\mathrm{pairs}} = \min(-W_+, W_-) - \Delta m$.

To illustrate this mechanism directly, we plot the complex energy spectrum near the phase boundary at $(J_{3L}, m_o) = (2.5, 0.64)$ in Fig.~\ref{fig:5}. In the spectrum shown in Fig.~\ref{fig:5} (a), two self-crossing lobes appear symmetrically above and below the real axis; because the spectrum obeys both chiral symmetry ($E \to -E$) and complex-conjugation symmetry ($E \to E^*$), the upper and lower lobes are exact mirror images of each other. We zoom in on the upper lobe in Fig.~\ref{fig:5} (b), which reveals the full crossing structure with two additional imaginary-axis Fermi points without encircling $E = 0$. These crossings increase $M_F$ and directly account for the mismatch between the EOS zero modes and $\min(-W_+, W_-)$ in the narrow transition regions in Fig.~\ref{fig:2} (b).

\subsection{$\kappa = 2$ model}

\begin{figure}[tbp]
  \centering
  \includegraphics[width=\columnwidth]{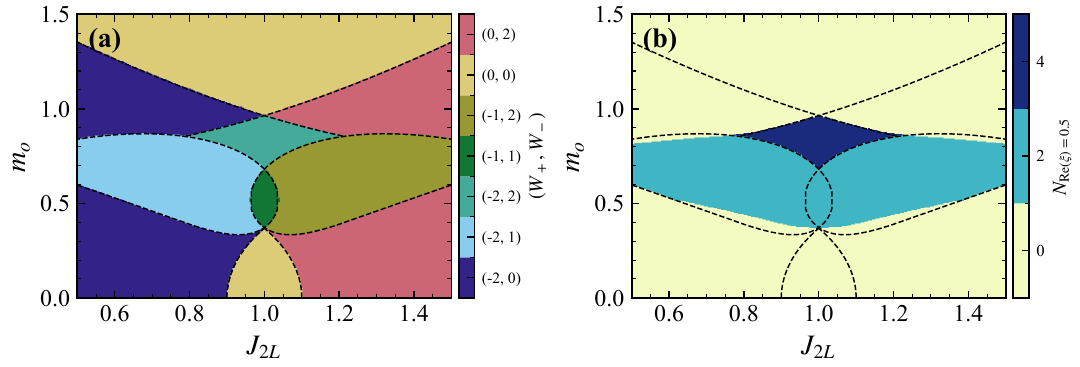}
  \caption{Bulk-entanglement correspondence for $\kappa = 2$. (a) Topological phase diagram $(W_+, W_-)$ in the $(J_{2L}, m_o)$ plane with analytical phase boundaries plotted as black dashed curves. (b) Phase diagram of $N_{\RePart(\xi)=0.5}$ for system size $N_s=128$ with the same analytical boundaries. Other parameters are $a_1=2$, $a_2=3$, $\varepsilon=0.1$, and $J_{2R}=2-J_{2L}$.}
  \label{fig:6}
\end{figure}

To generalize this correspondence, we extend the bulk-entanglement correspondence in Eq.~\eqref{eq:min_rule} to another hopping range. We consider the $\kappa = 2$ non-Hermitian moir\'e SSH model with $a_1 = 2$, $a_2 = 3$, $\varepsilon = 0.1$, and $J_{2R} = 2 - J_{2L}$. Here $\det h_+(k) = Q_+(w)$ is an exact quadratic polynomial in $w = e^{-iK}$, so the analytical winding numbers are strictly bounded in $W_+ \in \{0, -1, -2\}$ ($W_- \in \{0, 1, 2\}$) and the exact critical curves separating all topological phases can be found in Appendix~\ref{app:k2_boundaries}. Figure~\ref{fig:6} (a) shows the $(W_+, W_-)$ phase diagram in the $(J_{2L}, m_o)$ plane together with the exact analytical boundaries, and Fig.~\ref{fig:6} (b) presents the corresponding 2D map of $N_{\RePart(\xi)=0.5}$ computed at $N_s = 128$. Just like the $\kappa = 3$ model, $N_{\RePart(\xi)=0.5}$ equals $2\min(-W_+, W_-)$ in both real line-gap and point-gap phases, with all phase boundaries in good agreement with the analytical ones.

\section{Discussions and Conclusions\label{secf}}
Our findings highlight a correspondence unique to non-Hermitian chiral systems. In Hermitian topological insulators, the bulk Bloch invariants are in one-to-one correspondence with both the PBC entanglement zero modes and the physical edge states under OBC. In contrast, under non-reciprocal hoppings, the NHSE deforms OBC eigenstates onto the GBZ, causing physical OBC zero modes to be governed by non-Bloch winding numbers $(W_+^{\mathrm{GBZ}}, W_-^{\mathrm{GBZ}})$ rather than the Bloch invariants $(W_+, W_-)$~\cite{yao2018,okuma2020}. Nevertheless, our analytical and numerical results demonstrate that the PBC biorthogonal entanglement spectrum remains faithful to the Bloch winding pairs via $N_{\mathrm{pairs}} = \min(-W_+, W_-)$, even deep inside point-gap phases where the NHSE is prominent under OBC.

From an experimental perspective, non-reciprocal SSH chains with engineered long-range couplings and periodic modulations are within the reach of current photonic lattices and optical waveguide arrays~\cite{bergholtz2021}. Because the single-particle correlation matrix $C_{\mathcal{A}}$ is directly reconstructible from two-point Green's functions or steady-state biorthogonal mode projections, both the quantized $\RePart(\xi) = 0.5$ EOS counting and sublattice-cut localization can in principle be reconstructed from momentum-space correlation-matrix in synthetic lattices~\cite{lin2026experimental}.

To summarize, we have demonstrated that a generalized PBC bulk-entanglement correspondence in 1D non-Hermitian chiral SSH models holds for both real line-gap and point-gap topological phases. The chiral decoupling yields independent complex Berry phases and winding pairs $(W_+, W_-)$, whose sum $W_E = W_+ + W_-$ topologically separates real line-gap ($-W_+ = W_-$) from point-gap ($-W_+ \neq W_-$) phases. In both phases, we have numerically shown that the EOS zero-mode pairs reveal the minimum value of the winding pairs in both $\kappa = 3$ and $\kappa = 2$ moir\'e models. Using block Toeplitz matrix structure and Fisher-Hartwig jump factorization, we have analytically proven that the number of PBC biorthogonal EOS zero-mode pairs at $\RePart(\xi) = 0.5$ obeys $N_{\mathrm{pairs}} = \min(-W_+, W_-)$ in both gap regimes. Furthermore, we have unveiled robust sublattice-cut polarized localization of these entanglement edge modes and demonstrated how the gap structure drives a transition from area-law entanglement entropy scaling with vanishing effective central charge $c \approx 0$ in real line-gap phases to logarithmic scaling with $c \neq 0$ in point-gap phases.

\begin{acknowledgments} This work was supported by the Guangdong Basic and Applied Basic Research Foundation (Grant No. 2024B1515020018), the Science and Technology Program of Guangzhou (Grant No. 2024A04J3004), and the Open Fund of Key Laboratory of Atomic and Subatomic Structure and Quantum Control (Ministry of Education). Gemini 4 was used to assist with parts of analytical derivations and manuscript proofreading.

\end{acknowledgments}

\vspace{1em}
\textbf{Data Availability} \ The data that support the findings of this study are available from the corresponding author upon reasonable request.

\vspace{1em}
\textbf{Conflict of interest} \ The authors declare that they have no conflict of interest.
\vspace{1em}

\appendix

\section{Analytical phase boundaries for the $\kappa = 3$ moir\'e model}
\label{app:k3_boundaries}

For $a_1 = 2$, $a_2 = 3$, and $\kappa = 3$ with $r = J_{3R} = 4 - J_{3L}$, $s = 1 + \varepsilon$, and $u = 1 - \varepsilon$, expanding $\det h_+(k)$ in $w = e^{-iK}$ yields the following cubic polynomial
\begin{equation}
  Q_+(w) = A_3 w^3 + A_2 w^2 + A_1 w + A_0,
  \label{eq:app_cubic}
\end{equation}
with the four coefficients $A_i$
\begin{align}
  A_0 &= P_0 P_1^2, \nonumber \\
  A_1 &= -u^6 - 2 u^3 r (3 s^2 - \tfrac{15}{4}m_o^2) - P_1(P_1 + 2 P_0) r^2, \nonumber \\
  A_2 &= -2 u^3 r^3 + (P_0 + 2 P_1) r^4, \qquad A_3 = -r^6,
\end{align}
where $P_0 = s(s + 2 m_o)$, and $P_1 = (s + \frac{1}{2}m_o)(s - \frac{3}{2}m_o)$. The winding number $W_+ = -\sum_{j=1}^3 \Theta(1 - |w_j|)$ where $\{w_j\}$ are the roots of Eq.~\eqref{eq:app_cubic}. Topological transitions occur when a root crosses $|w| = 1$ at $w = e^{i0} = +1$, $w = e^{i\pi} = -1$, or a conjugate pair $w = e^{\pm i\theta}$, corresponding to the three algebraic boundary conditions
\begin{align}
  G_+(r, m_o) &= A_0 + A_1 + A_2 + A_3 = 0, \\
  G_-(r, m_o) &= A_0 - A_1 + A_2 - A_3 = 0, \\
  G_{\mathrm{pair}}(r, m_o) &= A_0^2 - A_3^2 - A_0 A_2 + A_1 A_3 = 0,
\end{align}
where $G_{\mathrm{pair}} = 0$ is subject to $|A_0 - A_2| < 2|A_3|$ (ensuring $|\cos\theta| = |(A_0 - A_2)/(2A_3)| < 1$). Solving these polynomials yields the five $W_+$ critical lines plotted in Fig.~\ref{fig:2}, while the five $W_-$ critical lines follow immediately via $J_{3L} \to 4 - J_{3L}$.

\section{Classification for the $\kappa = 2$ moir\'e model}
\label{app:k2_boundaries}

For $a_1 = 2$, $a_2 = 3$, and $\kappa = 2$ with $a = 1 + \varepsilon$, $b = 1 - \varepsilon$, and $c \equiv J_{2R} = 2 - J_{2L}$, the block $\det h_+(k)$ reduces to the exact quadratic polynomial $Q_+(w) = A_2 w^2 + A_1 w + A_0$, where
\begin{align}
  A_0 &= a(a + 2 m_o)\left(a^2 - a m_o - \tfrac{3}{4}m_o^2\right)^2, \nonumber \\
  A_1 &= -b^6 + 6 a b^4 c - (9 a^2 + 3 m_o^2) b^2 c^2 \nonumber \\
  &\quad + \left(2 a^3 + \tfrac{9}{2} a m_o^2 + \tfrac{1}{2}m_o^3\right) c^3, \nonumber \\
  A_2 &= c^6.
\end{align}
The root counting for quadratic polynomials gives the exact winding number $W_+ \in \{0, -1, -2\}$ directly as
\begin{equation}
  W_+ = \begin{cases}
    -1, & |A_0 + A_2| < |A_1|, \\
    -2, & |A_0 + A_2| > |A_1| \text{ and } |A_2| > |A_0|, \\
    0,  & |A_0 + A_2| > |A_1| \text{ and } |A_2| < |A_0|.
  \end{cases}
\end{equation}
Direct $0 \leftrightarrow -2$ transitions occur along $c = A_0^{1/6}$ (i.e., $J_{2L} = 2 \pm A_0^{1/6}$) subject to $|A_1| < 2 |A_0|$, whereas $-1 \leftrightarrow 0$ and $-1 \leftrightarrow -2$ transitions obey $|A_0 + A_2| = |A_1|$. Reflecting $J_{2L} \to 2 - J_{2L}$ yields the corresponding $W_-$ boundaries shown in Fig.~\ref{fig:6}.

\section{Real-space correlation matrix from the folded moir\'e Hamiltonian}
\label{app:corr_matrix}

In this appendix, we derive the exact real-space single-particle correlation matrix from the folded-momentum Bloch Hamiltonian $H(k)$ in the presence of the commensurate moir\'e modulation, together with its Fourier transform formulation.

\subsection{Lattice index decomposition and momentum folding}

The total number of original unit cells in the 1D chain is $L=N_sd_k$, where $d_k = a_1 a_2$ is the Brillouin-zone folding factor and $N_s = L/d_k$ is the number of moir\'e supercells. Any real-space unit-cell coordinate $j \in \{0, 1, \dots, L - 1\}$ can be uniquely decomposed as
\begin{equation}
  j = M d_k + r,
  \label{eq:app_R_decomp}
\end{equation}
where $M \in \{0, 1, \dots, N_s - 1\}$ labels the moir\'e supercell index, $r \in \{0, 1, \dots, d_k - 1\}$ labels the intra-supercell unit-cell position, and $\alpha \in \{A, B\}$ labels the sublattice index. Correspondingly, any crystal momentum $K \in [0, 2\pi)$ in the original BZ is uniquely folded into the mBZ $k \in [0, 2\pi/d_k)$ as
\begin{equation}
  K = k + \frac{2\pi l}{d_k},
  \label{eq:app_K_decomp}
\end{equation}
where $l \in \{0, 1, \dots, d_k-1\}$ is the momentum fold index.

\subsection{Folded-momentum correlation matrix}

The $2 d_k$-dimensional folded Hamiltonian $H(k)$ resides on the expanded basis
\begin{align}
  \Psi(k) &= (c_{k,A,l=0}, \dots, c_{k,A,l=d_k-1}, \nonumber \\
  &\qquad c_{k,B,l=0}, \dots, c_{k,B,l=d_k-1})^{T}.
\end{align}
Diagonalizing $H(k)$ yields $2d_k$ single-particle energies $E_n(k)$ and biorthonormal right and left eigenstates satisfying $H(k)|u_n^{R}(k)\rangle = E_n(k)|u_n^{R}(k)\rangle$, $H(k)^\dagger |u_n^{L}(k)\rangle = E_n^*(k)|u_n^{L}(k)\rangle$, and $\langle u_m^{L}(k)|u_n^{R}(k)\rangle = \delta_{mn}$ for $m, n \in \{1, \dots, 2d_k\}$. The half-filled ground state occupies all modes satisfying $\RePart\,E_n(k) < 0$, and the biorthogonal correlation matrix in the folded-momentum basis $(\alpha, l)$ reads
\begin{align}
  C_{(\alpha, l_1), (\beta, l_2)}(k) &= \langle \Psi_L | c_{k,\beta, l_2}^\dagger\, c_{k,\alpha, l_1} | \Psi_R \rangle \nonumber \\
  &= \sum_{\RePart E_n(k) < 0} u_{n,(\alpha, l_1)}^{R}(k)\, u_{n,(\beta, l_2)}^{L*}(k).
\end{align}

\subsection{Real-space operator transformation and correlation matrix}

The real-space annihilation operators $c_{j,\alpha}$ are related to the BZ momentum operators $c_{K,\alpha}$ by
\begin{equation}
  c_{j,\alpha} = \frac{1}{\sqrt{L}} \sum_{K \in \mathrm{BZ}} e^{i K j}\, c_{K,\alpha}.
  \label{eq:app_ft}
\end{equation}
Substituting Eqs.~\eqref{eq:app_R_decomp} and \eqref{eq:app_K_decomp} into Eq.~\eqref{eq:app_ft} gives
\begin{align}
  c_{M,r,\alpha} &= \frac{1}{\sqrt{L}} \sum_{k \in \mathrm{mBZ}} \sum_{l=0}^{d_k-1} \nonumber \\
  &\quad \times \exp\left[i\left(k + \frac{2\pi l}{d_k}\right)(M d_k + r)\right] c_{\alpha, l}(k).
  \label{eq:app_c_sub}
\end{align}
The exponent $(k + 2\pi l / d_k)(M d_k+ r) = k M d_k + k r + 2\pi l r / d_k + 2\pi l M$. Since $l, M \in \mathbb{Z}$, we have $e^{i 2\pi l M} = 1$, and Eq.~\eqref{eq:app_c_sub} simplifies to
\begin{equation}
  c_{M,r,\alpha} = \frac{1}{\sqrt{L}} \sum_{k \in \mathrm{mBZ}} e^{i k M d_k} e^{i k r} \left[\sum_{l=0}^{d_k-1} e^{i \frac{2\pi l r}{d_k}} c_{\alpha, l}(k)\right].
\end{equation}

The real-space correlation matrix element between sites $(M_1, r_1, \alpha)$ and $(M_2, r_2, \beta)$ is $C_{(M_1, r_1, \alpha), (M_2, r_2, \beta)} = \langle \Psi_L | c_{M_2, r_2, \beta}^\dagger c_{M_1, r_1, \alpha} | \Psi_R \rangle$. Using the orthogonality relation $\langle \Psi_L | c_{\beta, l_2}^\dagger(k_2) c_{\alpha, l_1}(k_1) | \Psi_R \rangle = \delta_{k_1, k_2}\, C_{(\alpha, l_1), (\beta, l_2)}(k_1)$, the double momentum sum collapses to a single sum over the mBZ:
\begin{align}
  &C_{(M_1, r_1, \alpha), (M_2, r_2, \beta)} = \frac{1}{L} \sum_{k \in \mathrm{mBZ}} e^{i k (M_1 - M_2) d_k} \nonumber \\
  &\quad \times e^{i k (r_1 - r_2)} \sum_{l_1, l_2 = 0}^{d_k-1} e^{i \frac{2\pi}{d_k}(l_1 r_1 - l_2 r_2)}\, C_{(\alpha, l_1), (\beta, l_2)}(k).
\end{align}

\bibliography{references}

\end{document}